\documentclass[aps,prl,twocolumn,amsmath,amssymb,nofootinbib,superscriptaddress,floatfix,reprint,longbibliography]{revtex4-2}

\usepackage{graphicx}
\usepackage{upgreek}
\usepackage{xcolor}
\usepackage[colorlinks=true,urlcolor=blue,linkcolor=blue,citecolor=blue]{hyperref}
\hypersetup{
    pdftitle={Evidence for an Intrinsic Full Superconducting Gap with Finite In-Gap Spectral Weight in Kagome CsV3Sb5},
    pdfauthor={Qiangtao Sui et al.}
}

\begin{document}

\title{Evidence for an Intrinsic Full Superconducting Gap with Finite In-Gap Spectral Weight in Kagome \texorpdfstring{CsV$_3$Sb$_5$}{CsV3Sb5}}

\author{Qiangtao Sui}
\affiliation{Beijing National Laboratory for Condensed Matter Physics and Institute of Physics, Chinese Academy of Sciences, Beijing 100190, China}

\author{Zhan Wang}
\affiliation{Beijing National Laboratory for Condensed Matter Physics and Institute of Physics, Chinese Academy of Sciences, Beijing 100190, China}

\author{Jin-Tao Jin}
\affiliation{Department of Physics, The Hong Kong University of Science and Technology, Clear Water Bay, Kowloon 999077, Hong Kong, China}

\author{Xiutong Deng}
\affiliation{Beijing National Laboratory for Condensed Matter Physics and Institute of Physics, Chinese Academy of Sciences, Beijing 100190, China}
\affiliation{School of Physical Sciences, University of Chinese Academy of Sciences, Beijing 100190, China}

\author{Kun Jiang}
\affiliation{Beijing National Laboratory for Condensed Matter Physics and Institute of Physics, Chinese Academy of Sciences, Beijing 100190, China}
\affiliation{School of Physical Sciences, University of Chinese Academy of Sciences, Beijing 100190, China}

\author{Yi Zhou}
\affiliation{Beijing National Laboratory for Condensed Matter Physics and Institute of Physics, Chinese Academy of Sciences, Beijing 100190, China}

\author{Youguo Shi}
\affiliation{Beijing National Laboratory for Condensed Matter Physics and Institute of Physics, Chinese Academy of Sciences, Beijing 100190, China}

\author{Dong Chen}
\affiliation{College of Physics, Qingdao University, Qingdao 266071, China}

\author{Jiandi Zhang}
\affiliation{Beijing National Laboratory for Condensed Matter Physics and Institute of Physics, Chinese Academy of Sciences, Beijing 100190, China}
\affiliation{School of Physical Sciences, University of Chinese Academy of Sciences, Beijing 100190, China}

\author{Shuheng Pan}
\email{span@iphy.ac.cn}
\affiliation{Beijing National Laboratory for Condensed Matter Physics and Institute of Physics, Chinese Academy of Sciences, Beijing 100190, China}
\affiliation{School of Physical Sciences, University of Chinese Academy of Sciences, Beijing 100190, China}

\date{\today}

\begin{abstract}
Whether the superconducting gap in kagome CsV$_3$Sb$_5$ has nodes remains debated.
We address this question using scanning tunneling microscopy at a base temperature of 5~mK, with an instrumental energy resolution better than 20~$\upmu$eV.
Clean crystals from a growth batch with a residual resistivity ratio (RRR) of 323 show a flat, U-shaped gap with a zero-bias conductance of 4.5\% of its value at $-1$~mV.
At isolated Sb vacancies in the V--Sb plane, the gap remains open while the weak shoulders near $\pm0.47$~mV are suppressed.
A lower-RRR sample shows a V-shaped spectrum and a higher normalized zero-bias conductance of 17\%, yet retains the same 0.29~meV coherence peak.
These observations support a nodeless gap in clean CsV$_3$Sb$_5$.
In a separate test for a proposed pair-density wave, we detect no signature of descendant bidirectional $4\times4$ charge order in the topograph or the $dI/dV$ maps at $\pm0.15$~mV.
Detection thresholds range from 0.3 to 0.6 times the $2\times2$ charge-density-wave amplitude, depending on the map and wave-vector family.
\end{abstract}

\maketitle

\textbf{Introduction.}---Kagome metals $A$V$_3$Sb$_5$ ($A=\mathrm{K}$, Rb, Cs) exhibit Dirac dispersions and van Hove singularities alongside multiple electronic orders~\cite{2019Toberer,2020Wilson,2023Hud,2024Ortiza,2026Wilson,Kang2022CDW,Hu2022VanHove,Fu2021QuantumTransport}.
In CsV$_3$Sb$_5$, $2\times2$ charge-density-wave (CDW) order sets in at $T_{\mathrm{CDW}}\approx94$~K, well above the reported superconducting transition at $T_c\approx2.5$~K~\cite{2020Wilson,Ortiz2021CDW,Li2021CDW}.
Experiments also report broken rotational symmetry and possible time-reversal symmetry breaking~\cite{Zhao2021CDW,Nie2022CDW,Xu2022NematicKerr,Guo2022CDW,Khasanov2022CDW,Saykin2023PolarKerr}.
These observations have motivated theoretical studies of unconventional pairing~\cite{Feng2021ChiralFlux,Denner2021ChargeOrder,Wu2021UnconventionalPairing,Tazai2022BeyondMigdal,Fernandes2026LoopCurrent}.

Does the superconducting gap in CsV$_3$Sb$_5$ have nodes?
Several bulk probes support a nodeless gap~\cite{2021Luo,2021Yuan,2022Lei,Shan2022SC,2023Goh,2024Carrington}, and photoemission finds nodeless gaps in related Nb- and Ta-substituted crystals~\cite{2023Okazaki}.
Electron irradiation makes the gap more isotropic while leaving it open, consistent with sign-preserving pairing~\cite{2023Shibauchi}.
Scanning tunneling microscopy (STM) studies report both U- and V-shaped spectra~\cite{2021Fengc,2021Gao,Song2026ChiralPDW}.
Xu \emph{et al.} observed both line shapes on the same surface termination and found no in-gap states at a defect assigned to an Sb vacancy~\cite{2021Fengc}.
Other measurements find low-energy quasiparticles~\cite{2024Lia,Hossain2025SC} or strong gap anisotropy~\cite{Mine2025SC,Zhao2026SC}.
The unresolved question is whether the low-energy spectral weight requires intrinsic nodes.

A separate question is whether pairing is spatially modulated in a pair-density wave (PDW).
STM studies have reported signatures attributed to a PDW near $\tfrac34Q_{\mathrm{Bragg}}$, where $Q_{\mathrm{Bragg}}$ is the magnitude of an atomic Bragg vector~\cite{2021Gao,Li2023FermiPockets}.
Other studies reported modulations at different periods, including a $2\times2$ pairing modulation~\cite{Deng2024SC} and a $4\times4$ gap modulation on a reconstructed Cs surface~\cite{Han2025SC}.
More recent conductance maps found no support for an additional PDW modulation within their sensitivity~\cite{Greenberg2026QPI}.
The proposed PDW can induce bidirectional $4\times4$ charge order~\cite{2022Zhou,Zhou2022ChernPDW,Yao2025KagomePDW,Yin2026PDWReview}.

Here we address both questions using STM at 5~mK.
We characterize the superconducting gap in clean samples, test its response at isolated Sb vacancies, and compare these spectra with those from lower-RRR samples.
We determine the detection thresholds for this signature in the topograph and conductance maps.

\begin{figure*}[tb]
    \centering
    \includegraphics[width=\textwidth]{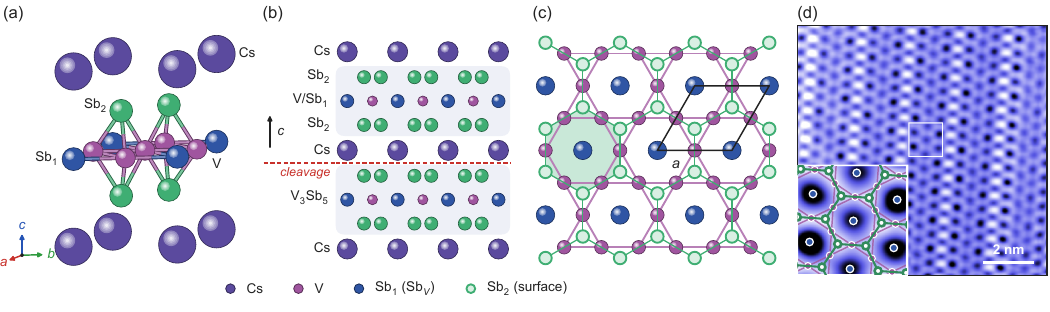}
    \caption{Crystal structure and Sb-terminated surface of CsV$_3$Sb$_5$.
    (a) Crystal structure based on the single-crystal refinement of Ref.~\cite{2019Toberer}.
    (b) Side view of alternating V$_3$Sb$_5$ slabs (shaded) and Cs layers.
    Each slab contains a V--Sb$_1$ plane between two honeycomb Sb$_2$ layers.
    The red dashed line marks the cleavage plane between Cs and Sb$_2$.
    (c) Top view of the V--Sb$_1$ plane (filled circles) and the overlying Sb$_2$ honeycomb (open circles).
    The shaded hexagon highlights a surface Sb$_2$ hexagon centered above an Sb$_1$ site, denoted Sb$_V$.
    The black rhombus outlines the in-plane unit cell.
    (d) Atomic-resolution STM topograph acquired at 5~mK with $V_{\mathrm{bias}}=100$~mV and $I_{\mathrm{tip}}=100$~pA.
    The inset magnifies the boxed $1.2\times1.2$~nm$^2$ region and overlays the lattice from (c): the surface Sb$_2$ honeycomb in green, the underlying V kagome lattice in magenta, and the projected Sb$_V$ sites in blue.}
    \label{fig:structure}
\end{figure*}

\textbf{Nodeless gap in clean samples.}---CsV$_3$Sb$_5$ crystallizes in the layered hexagonal space group $P6/mmm$ [Fig.~\ref{fig:structure}(a)].
Each V$_3$Sb$_5$ slab contains a central V--Sb$_1$ plane, in which the V atoms form a kagome lattice and the Sb$_1$ atoms occupy its hexagon centers, sandwiched between two honeycomb Sb$_2$ layers.
Cs layers separate the slabs and act primarily as charge reservoirs.
The resulting weak interlayer coupling facilitates surface-sensitive STM measurements.

Single crystals were grown by a self-flux method.
We characterize crystal quality by the residual resistivity ratio, $\mathrm{RRR}=\rho(300\,\mathrm{K})/\rho(4\,\mathrm{K})$.
Measurements on one crystal from each growth batch give $\mathrm{RRR}=323$ for the high-RRR samples and 43 for the lower-RRR samples [Figs.~\ref{fig:resistivity}(a) and \ref{fig:resistivity}(b)].
We studied two high-RRR and three lower-RRR samples and probed multiple regions separated by approximately $0.5$~mm on each sample.

Samples were cleaved \emph{in situ} at approximately 30~K between the Cs and Sb layers, exposing Cs- and Sb-terminated surfaces.
The ordered surface shown in Fig.~\ref{fig:structure}(d), previously identified as Sb terminated~\cite{2021Fengc,2021Chene,2021Gao}, has a honeycomb lattice with lattice constant $a_0$, a $2a_0\times2a_0$ superstructure, and a unidirectional $4a_0$ modulation with orientations along the three crystallographic axes.
Because Cs-terminated surfaces are mostly disordered, all subsequent measurements were performed on Sb-terminated surfaces.

\begin{figure*}[tb]
    \centering
    \includegraphics[width=\textwidth]{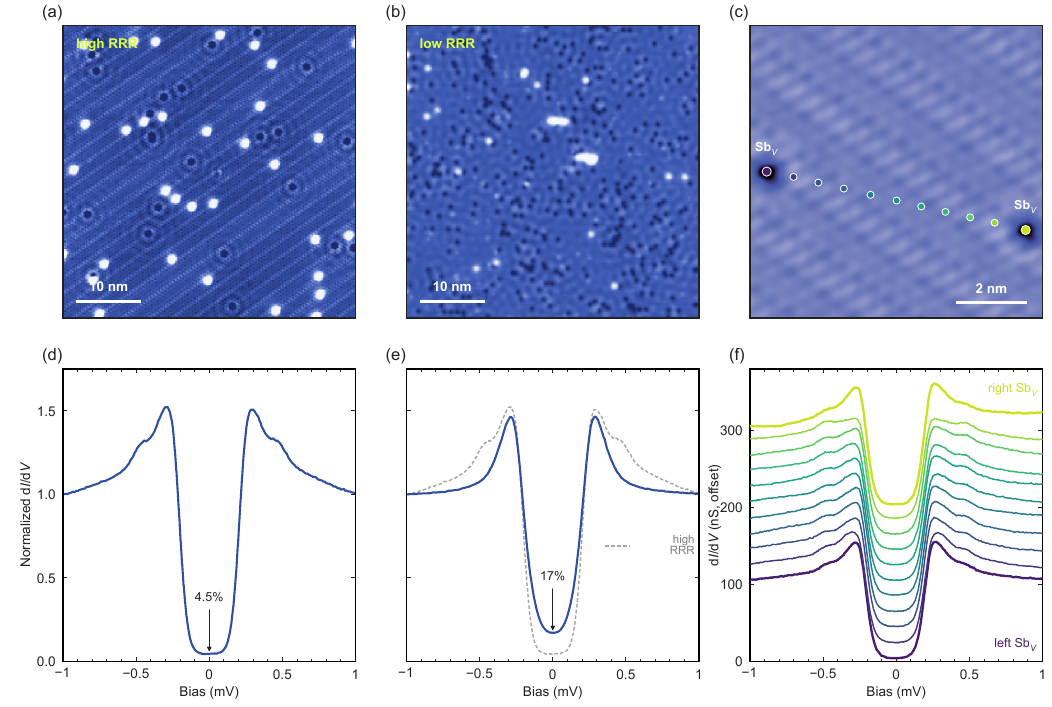}
    \caption{Surface defects and superconducting spectra in CsV$_3$Sb$_5$.
    All data were acquired at 5~mK on Sb-terminated surfaces.
    (a,b) $45\times45$~nm$^2$ topographs of high- and lower-RRR samples, respectively.
    Bright protrusions are residual Cs adatoms, and dark depressions are Sb$_V$ vacancies.
    The vacancy densities correspond to 0.3\% and 3.2\% of surface unit cells in (a) and (b), respectively.
    Rings around the vacancies in (a) are consistent with Friedel oscillations.
    (c) Topograph of two isolated Sb$_V$ vacancies in a high-RRR sample.
    The 11 colored dots mark the positions of the spectra in (f), spaced by about 0.75~nm.
    The tunneling set point for (a--c) was $V_{\mathrm{bias}}=100$~mV and $I_{\mathrm{tip}}=10$~pA.
    (d,e) Differential-conductance spectra of the samples in (a,b), each normalized to its value at $-1$~mV.
    The arrows mark normalized zero-bias conductances of 4.5\% and 17\% in (d) and (e), respectively.
    The dashed curve in (e) reproduces the high-RRR spectrum in (d).
    (f) Spectra at the matching positions in (c), with successive traces offset vertically by 20~nS.
    The bottom and top traces were acquired at the left and right vacancies, respectively.
    For (d--f), the tunneling set point was $V_{\mathrm{bias}}=-1$~mV and $I_{\mathrm{tip}}=100$~pA, with $V_{\mathrm{rms}}=5~\upmu\mathrm{V}$.}
    \label{fig:samples}
\end{figure*}

At 5~mK, the representative high-RRR spectrum in Fig.~\ref{fig:samples}(d) exhibits a flat, U-shaped gap with a zero-bias conductance of only 4.5\% of its value at $-1$~mV, demonstrating a fully open gap.
A dominant coherence peak at 0.29~meV is accompanied by a weak shoulder near 0.47~meV, a feature reported previously~\cite{2021Fengc}.
The shoulder's excess above the local background is about 3\% of $dI/dV$ at $-1$~mV.
The U-shaped gap and shoulder were reproduced in every high-RRR sample and measured region, whereas the shoulder was absent from every lower-RRR sample.

\textbf{Full gap at isolated Sb vacancies.}---Two defect types appear on the Sb-terminated surface: bright Cs protrusions and dark depressions [Fig.~\ref{fig:samples}(a)].
The lattice overlay in Fig.~\ref{fig:structure}(d) places the dark depressions at Sb$_1$ sites in the V--Sb$_1$ plane, directly beneath the centers of surface Sb$_2$ hexagons.
We denote these defects Sb$_V$ vacancies.
The strong $p_z$ character of Sb$_V$ states near the Fermi level provides an efficient tunneling channel, accounting for the pronounced dark contrast when an Sb$_V$ atom is absent.
The high-RRR topograph also shows concentric rings around the vacancies, consistent with Friedel oscillations from vacancy scattering.

Figure~\ref{fig:samples}(f) follows the $\mathrm{d}I/\mathrm{d}V$ spectrum along a line between two Sb$_V$ vacancies.
Away from the vacancies, the spectra reproduce the clean-area line shape in Fig.~\ref{fig:samples}(d).
At each vacancy, the gap remains fully open and the zero-bias conductance is lowest along the line.
The coherence-peak energy remains within 0.26--0.30~meV, while its height increases by about 10\%.
For each spectrum in Fig.~\ref{fig:samples}(f), we express the background-subtracted shoulder amplitude near 0.47~meV as a percentage of the conductance at $-1$~mV.
The normalized amplitude falls about fivefold, from about 2--4\% away from the vacancies to below 1\% at the vacancies.
This suppression is confined to within approximately 1~nm of each vacancy.

The spatial extent of the shoulder suppression is much shorter than the in-plane coherence length, $\xi_{ab}\approx20$~nm~\cite{2024Carrington}.
The persistence of the fully open gap, together with the localized suppression of the shoulder, is consistent with a reduced Sb$_V$ $p_z$ tunneling contribution rather than local suppression of superconductivity.
The stronger response of the shoulder suggests that the states contributing to it have greater Sb$_V$ $p_z$ weight at the surface than those forming the main coherence peak.

The bright protrusions are residual Cs adatoms left by cleavage~\cite{2021Gao,2021Chene}.
Using the STM tip, we gathered these adatoms into clusters and compared $\mathrm{d}I/\mathrm{d}V$ spectra acquired in Cs-rich and Cs-free regions.
The spectra are nearly unchanged, showing that residual Cs adatoms do not appreciably alter the superconducting gap.
Together with the isolated-vacancy measurements, this result shows that neither residual Cs adatoms nor isolated Sb$_V$ vacancies introduce detectable in-gap states.

\textbf{V-shaped spectrum in a lower-RRR sample.}---The lower-RRR sample has an Sb$_V$-vacancy density about ten times that of the high-RRR sample, 3.2\% versus 0.3\% of surface unit cells.
Its $\mathrm{d}I/\mathrm{d}V$ spectrum [Fig.~\ref{fig:samples}(e)] is V-shaped, and the normalized zero-bias conductance increases from 4.5\% to 17\%.
Despite this additional low-energy spectral weight, the dominant coherence peak remains at 0.29~meV, while the shoulder near 0.47~meV is absent.
Similar V-shaped spectra have previously been interpreted as evidence for gap nodes~\cite{2021Gao,2021Fengc}.
The contrast with the U-shaped spectra of the high-RRR samples shows that the V shape is sample dependent.

\begin{figure*}[tb]
    \centering
    \includegraphics[width=\textwidth]{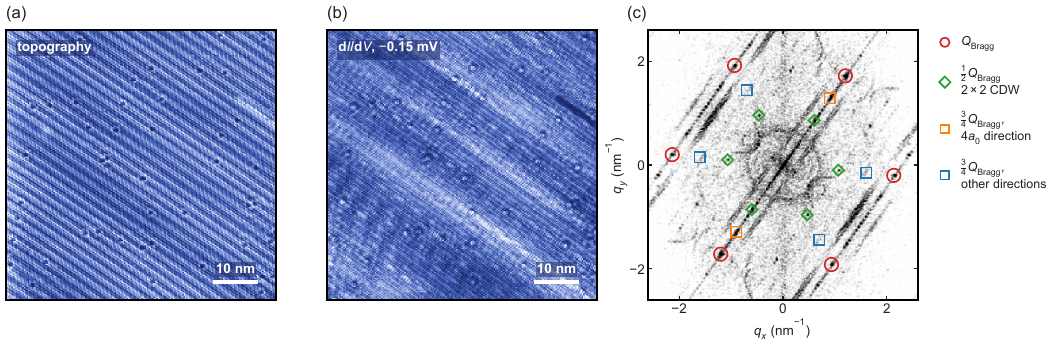}
    \caption{In-gap conductance and unidirectional $4a_0$ modulation on the Sb-terminated surface.
    (a) $60\times60$~nm$^2$ topograph of a high-RRR CsV$_3$Sb$_5$ sample.
    (b) Differential-conductance ($dI/dV$) map at $-0.15$~mV over the same field of view ($400\times400$ pixels).
    (c) Fourier amplitude of (b).
    Red circles mark the six atomic Bragg peaks, and green diamonds mark the $2\times2$ CDW peaks at $\tfrac12Q_{\mathrm{Bragg}}$.
    The Fourier streaks align with the wave vector of the unidirectional $4a_0$ modulation visible in (a).
    Squares mark reference positions at $\tfrac34Q_{\mathrm{Bragg}}$: orange along the modulation direction and blue along the two other Bragg directions tested in Fig.~\ref{fig:ratio}.
    All data were acquired at 5~mK in zero magnetic field with a tunneling set point of $V_{\mathrm{bias}}=-10$~mV and $I_{\mathrm{tip}}=1$~nA and a lock-in modulation amplitude of $V_{\mathrm{rms}}=100~\upmu\mathrm{V}$.}
    \label{fig:qpi}
\end{figure*}

\textbf{Search for descendant bidirectional $4\times4$ charge order.}---Previous STM studies attributed modulations near $\tfrac34Q_{\mathrm{Bragg}}$ in CsV$_3$Sb$_5$ to a PDW~\cite{2021Gao}.
Because the $2\times2$ CDW already exists above $T_c$, it cannot by itself diagnose a PDW.
We instead search for its descendant bidirectional $4\times4$ charge order.
For the proposed PDW wave vectors $\mathbf{Q}_\alpha=\mathbf{G}_\alpha/4$, equivalent harmonics of this charge order occur at $\pm\tfrac14Q_{\mathrm{Bragg}}$ and $\pm\tfrac34Q_{\mathrm{Bragg}}$, where $\mathbf{G}_\alpha$ are the three in-plane Bragg vectors of the Sb lattice (see End Matter).
Figure~\ref{fig:qpi} shows a $60\times60$~nm$^2$ topograph and the corresponding $\mathrm{d}I/\mathrm{d}V$ map at $-0.15$~mV, inside the superconducting gap.
Its Fourier transform [Fig.~\ref{fig:qpi}(c)] resolves six Bragg peaks and $2\times2$ CDW peaks, together with a unidirectional $4a_0$ modulation along one lattice direction that is also visible in the topograph.

\begin{figure*}[tb]
    \centering
    \includegraphics[width=\textwidth]{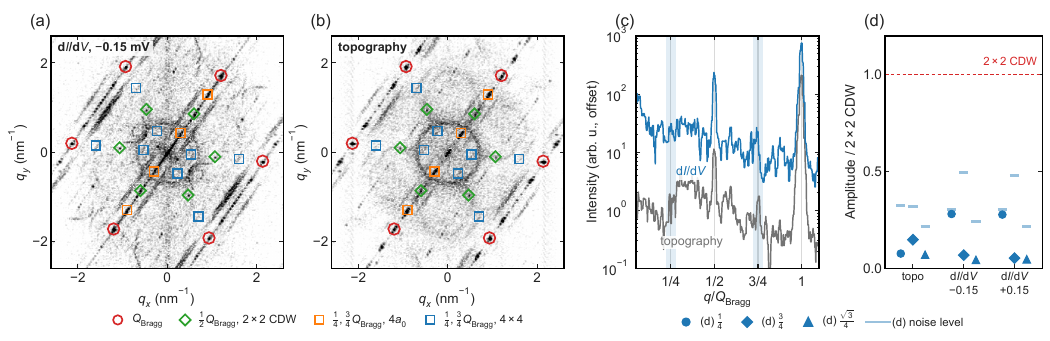}
    \caption{Test for bidirectional $4\times4$ charge order.
    (a,b) Fourier amplitudes of the $dI/dV$ map at $-0.15$~mV and the corresponding topograph [Fig.~\ref{fig:qpi}(b) and (a), respectively].
    Red circles mark atomic Bragg peaks, and green diamonds mark $2\times2$ CDW peaks.
    Blue squares mark test positions at $\tfrac14Q_{\mathrm{Bragg}}$ and $\tfrac34Q_{\mathrm{Bragg}}$ along the two Bragg directions free of the unidirectional $4a_0$ modulation; orange squares mark the same fractions along the modulation direction.
    (c) Radial linecuts from (a,b), averaged over both signs of the two Bragg directions marked in blue.
    Each curve is normalized to its median and offset vertically for clarity.
    Shaded bands mark $\tfrac14Q_{\mathrm{Bragg}}$ and $\tfrac34Q_{\mathrm{Bragg}}$.
    (d) Peak-to-peak modulation amplitudes from real-space fits to the topograph and $dI/dV$ maps at $\pm0.15$~mV.
    Circles, diamonds, and triangles denote the $\tfrac14Q_{\mathrm{Bragg}}$, $\tfrac34Q_{\mathrm{Bragg}}$, and $\tfrac{\sqrt3}{4}Q_{\mathrm{Bragg}}$ wave-vector families, respectively.
    Short horizontal bars show the corresponding noise levels (see End Matter).
    Both quantities are normalized to the mean $2\times2$ CDW amplitude in each channel (red dashed line).
    No fitted amplitude exceeds its corresponding noise level.}
    \label{fig:ratio}
\end{figure*}

The proposed PDW also generates difference harmonics at $\tfrac{\sqrt3}{4}Q_{\mathrm{Bragg}}$ (see End Matter).
We therefore test modulations at $\tfrac14Q_{\mathrm{Bragg}}$, $\tfrac34Q_{\mathrm{Bragg}}$, and $\tfrac{\sqrt3}{4}Q_{\mathrm{Bragg}}$.
We fit the first two harmonic families along the two Bragg directions free of the unidirectional $4a_0$ modulation and the difference harmonics at their calculated wave vectors.
The fitted amplitudes lie below the noise level for all three families in every channel [Fig.~\ref{fig:ratio}(d)].

The $2\times2$ CDW amplitude is 0.7--0.8\% of the mean conductance in the in-gap maps and 10\% of the atomic corrugation in the topograph.
By adding test modulations to the measured maps, we obtain detection thresholds of 0.3--0.6 times the $2\times2$ CDW amplitude, depending on the channel and wave-vector family (see End Matter).
Figure~3(d) of Jin \emph{et al.}~\cite{2022Zhou} shows that the Fourier amplitude of the local density of states at the descendant charge-order wave vectors varies with energy.
Our detection thresholds therefore quantify the sensitivity of the 5~mK topograph and the two $dI/dV$ maps at $\pm0.15$~mV.
They do not directly bound the static charge-order amplitude or exclude stronger tunneling contrast at other biases.

\textbf{Discussion.}---The flat, U-shaped tunneling spectra support a nodeless superconducting gap in clean CsV$_3$Sb$_5$.
The gap remains open at isolated Sb$_V$ vacancies.
A nodeless gap is consistent with bulk measurements~\cite{2021Luo,2022Lei,2024Carrington,Kaczmarek2025Penetration} and with the persistence of a full gap after electron irradiation~\cite{2023Shibauchi}.
Photoemission finds nodeless gaps in Nb- and Ta-substituted crystals~\cite{2023Okazaki} and shows that gap anisotropy varies among Fermi-surface sheets in undoped CsV$_3$Sb$_5$~\cite{Mine2025SC}.
By contrast, the lower-RRR sample shows a V-shaped spectrum while retaining the main coherence peak at the same energy.
This sample dependence shows why low-energy quasiparticles inferred from tunneling~\cite{2021Gao,2021Fengc} or residual thermal conductivity~\cite{2024Lia} need not imply intrinsic gap nodes.

At 5~mK, neither the topograph nor the $dI/dV$ maps at $\pm0.15$~mV show detectable contrast at the tested descendant wave vectors.
Greenberg \emph{et al.} observed Fourier peaks near $\tfrac34Q_{\mathrm{Bragg}}$ whose spectra largely followed the spatially averaged density of states~\cite{Greenberg2026QPI}.
The detection thresholds range from 0.3 to 0.6 times the $2\times2$ CDW amplitude, depending on the channel and wave-vector family.
A peak near $\tfrac34Q_{\mathrm{Bragg}}$ alone does not establish a PDW; the relevant signature is bidirectional descendant charge order.
The maps do not exclude weaker contrast, contrast at other biases, or order that appears only above $T_c$.

Several observations remain unexplained.
First, the zero-bias conductance in the representative clean spectrum [Fig.~\ref{fig:samples}(d)] is 4.5\% of its value at $-1$~mV.
The spectra alone cannot determine whether this residual conductance comes from gap anisotropy, residual scattering, localized in-gap states, or low-energy spectral weight associated with the CDW.

Second, the shoulder near 0.47~meV weakens at isolated Sb$_V$ vacancies and is absent in the measured lower-RRR samples, while the main coherence peak persists.
A nearby van Hove singularity is one possible explanation, given the nearly $3/4$ filling and nearly nested Fermi surface~\cite{Kang2022CDW,Hu2022VanHove,2022Zhou}.
A second superconducting gap on Sb $p_z$-derived states or another band-structure feature could also account for the shoulder.
Momentum-resolved measurements report gaps that vary across Fermi-surface sheets in undoped CsV$_3$Sb$_5$~\cite{Mine2025SC,Greenberg2026QPI} and nearly orbital-independent gaps in substituted crystals~\cite{2023Okazaki}.
The present spectra do not distinguish among these possible origins of the shoulder.

Third, the full gap persists at isolated Sb$_V$ vacancies in the high-RRR sample.
In the lower-RRR sample, the V-shaped spectrum extends throughout the measured regions.
The coherence-peak separation changes little between the representative U- and V-shaped spectra in Fig.~\ref{fig:samples}(d,e): 0.57 and 0.58~meV, respectively.
Scattering from other defects or coherent scattering among nearby defects could redistribute low-energy spectral weight.
Finally, the unidirectional $4a_0$ modulation appears in both the topograph and the conductance map.
A structural origin, such as subsurface vacancies, remains possible, but the present data do not establish its origin or its relation to charge order.

\begin{acknowledgments}
We acknowledge support from the National Natural Science Foundation of China (Grants No.~12494590, No.~12174428, and No.~12274279), the Chinese Academy of Sciences Project for Young Scientists in Basic Research (Grant No.~2022YSBR-048), the Innovation Program for Quantum Science and Technology (Grant No.~2021ZD0302500), and the Chinese Academy of Sciences under Contract No.~JZHKYPT-2021-08.
\end{acknowledgments}

\bibliography{reference}

\section*{End Matter}

\textbf{Crystal growth.} Single crystals of CsV$_3$Sb$_5$ were grown by a self-flux method.
For the high-RRR batch, we loaded a mixture of Cs$_x$Sb$_y$ eutectic and VSb$_2$ into an alumina crucible.
We sealed the crucible inside a tantalum tube, then sealed the tantalum tube inside an evacuated quartz tube.
We held the assembly at 1000~$^\circ$C for 20~h and cooled it to 400~$^\circ$C at 3~$^\circ$C/h.
We then switched off the furnace and let the assembly cool to room temperature.
We removed the residual flux with deionized water.
For the lower-RRR samples, Cs, V, and Sb in a molar ratio of 11:3:35 were sealed in a tantalum crucible, which was then enclosed in a quartz tube sealed under high vacuum.
The assembly was heated to 1373~K, held for 24~h, and slowly cooled to 500~K.
The resulting silvery crystals were separated from the flux by centrifugation.
The STM measurements used two samples from the high-RRR batch ($\mathrm{RRR}=323$) and three from the lower-RRR batch ($\mathrm{RRR}=43$).

\begin{figure}[tb]
    \centering
    \includegraphics[width=\columnwidth,trim=0bp 0bp 244.8bp 0bp,clip]{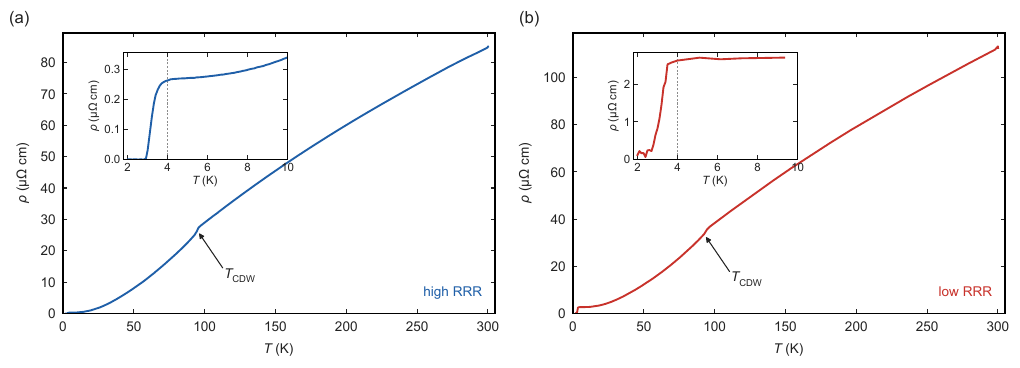}\par\smallskip
    \includegraphics[width=\columnwidth,trim=244.8bp 0bp 0bp 0bp,clip]{FigS1.pdf}
    \caption{Temperature-dependent resistivity of CsV$_3$Sb$_5$ crystals from the (a) high-RRR and (b) lower-RRR growth batches.
    Arrows mark the CDW kinks at 95~K in (a) and 93~K in (b).
    Insets show the low-temperature resistivity.
    Dashed lines mark 4~K, the reference temperature used to calculate $\mathrm{RRR}=\rho(300\,\mathrm{K})/\rho(4\,\mathrm{K})$.}
    \label{fig:resistivity}
\end{figure}

\textbf{Sample characterization.} Fig.~\ref{fig:resistivity}(a) shows the resistivity of a crystal from the high-RRR growth batch.
The resistivity shows a kink at the CDW transition ($T_{\mathrm{CDW}}=95$~K) and reaches zero below 2.9~K.
Because the resistivity continues to decrease as the crystal approaches the superconducting transition, $\rho(300\,\mathrm{K})/\rho(T_{\mathrm{ref}})$ is 323, 314, 307, and 250 at $T_{\mathrm{ref}}=4$, 5, 6, and 10~K, respectively.
We use $T_{\mathrm{ref}}=4$~K for both batches, giving $\mathrm{RRR}=323$ for the high-RRR batch.

Fig.~\ref{fig:resistivity}(b) shows the resistivity of a crystal from the lower-RRR growth batch.
The CDW kink at 93~K lies within one measurement step of the 95~K kink in the high-RRR crystal.
The resistivity drops to 10\% of its 5~K value at 2.7~K and remains at 2--9\% of that value down to 2~K, the lowest measured temperature.
The resistivity ratio ranges from 41 to 43 across the same four reference temperatures, giving $\mathrm{RRR}=43$ at $T_{\mathrm{ref}}=4$~K.

\textbf{STM measurements.} Our group built the dilution-refrigerator STM used in this study.
It has a base temperature of 5~mK and an instrumental energy resolution better than 20~$\upmu$eV.
We cleaved the samples \emph{in situ} at approximately 30~K and transferred them directly to the STM head.
Using multiple tungsten tips, we measured differential conductance with a lock-in amplifier at 937.3~Hz.
The figure captions give the modulation amplitudes.
For the analysis in Figs.~\ref{fig:qpi} and \ref{fig:ratio}, we acquired conductance maps at $-0.15$ and $+0.15$~mV on a $400\times400$ grid over a $60\times60$~nm$^2$ field of view.

\textbf{Spectral analysis.} We extracted peak and shoulder energies and amplitudes without fitting a gap model.
On each bias side, we located the shoulder at the most negative curvature of the smoothed spectrum between $|V|=0.40$ and 0.65~mV.
We subtracted the straight-line background joining the conductance at those endpoints and divided the excess by $dI/dV$ at $-1$~mV in the same spectrum.
In Figs.~\ref{fig:samples}(d) and \ref{fig:samples}(e), we report the zero-bias conductance as a percentage of the conductance at $-1$~mV in the same spectrum.

\textbf{Pair-density-wave criterion.} A pair-density wave (PDW) can induce charge modulations at differences between its pairing wave vectors.
In the proposed $4\times4$ state, the three vectors $\mathbf{Q}_\alpha=\mathbf{G}_\alpha/4$ sum to zero, so pairing components at $\mathbf{Q}_\alpha$ and $-\mathbf{Q}_\beta$ with $\alpha\ne\beta$ can generate charge order at $\mathbf{Q}_\alpha+\mathbf{Q}_\beta=-\mathbf{Q}_\gamma$~\cite{2022Zhou}.
We test for this bidirectional $4\times4$ charge order at $\pm\tfrac14Q_{\mathrm{Bragg}}$ and $\pm\tfrac34Q_{\mathrm{Bragg}}$.
These harmonics probe the same lattice periodicity, but their intensities can differ because of structure within the unit cell.
We also test the distinct harmonics $\pm(\mathbf{Q}_\alpha-\mathbf{Q}_\beta)$, which have magnitude $\tfrac{\sqrt3}{4}Q_{\mathrm{Bragg}}$.
The $2\times2$ CDW sets in above $T_c$ and does not by itself diagnose a PDW.

\textbf{Image analysis.} For the Fourier plots, we subtracted a plane from each map, flattened the scan lines, and applied a Hann window before Fourier transformation.
To measure modulation amplitudes, we fitted the flattened topograph and the unflattened conductance maps in real space.
At each test wave vector $\mathbf{q}$ (in cycles per nanometre), we fitted $c_0+A\cos(2\pi\mathbf{q}\cdot\mathbf{r})+B\sin(2\pi\mathbf{q}\cdot\mathbf{r})$.
We report the peak-to-peak amplitude $2\sqrt{A^2+B^2}$ in picometres for the topograph and divide it by $|c_0|$ for the conductance maps.
For each wave-vector family, we report the largest fitted amplitude.

For each wave-vector family and channel, we estimated the noise from fits at 300 random wave vectors with magnitudes within $0.05$~nm$^{-1}$ of the family's mean magnitude.
We excluded points within $0.2$~nm$^{-1}$ of the $4a_0$ and CDW superlattice vectors or within $0.35$~nm$^{-1}$ of the $4a_0$ streak.
We used the 99th percentile of the fitted amplitudes as the noise level and counted a measured amplitude as a signal only if it exceeded that level.

For each channel and wave-vector family, we added sinusoidal modulations of known peak-to-peak amplitude to the map, one at a time, using 20 random wave vectors selected by the same criteria as for the noise estimate and assigning a random phase to each trial.
The detection threshold was the smallest tested input amplitude for which the fitted amplitude exceeded the noise level in at least 19 of 20 trials.
For each channel, we normalized the measured amplitudes, noise levels, and detection thresholds to the mean $2\times2$ CDW amplitude at $\tfrac12Q_{\mathrm{Bragg}}$ along the two Bragg directions free of the unidirectional $4a_0$ modulation.

Separately, we estimated defect densities by applying thresholds of 4--6 times the robustly estimated image-noise standard deviation to background-subtracted topographs.

\vspace{1.5\baselineskip}
\noindent\fbox{\parbox{\dimexpr\columnwidth-2\fboxsep-2\fboxrule\relax}{\textbf{Significance.} In quantum materials, disorder and coexisting electronic orders can obscure the signatures of superconducting pairing.
Using scanning tunneling microscopy at 5~mK, we find that the superconducting gap in clean kagome CsV$_3$Sb$_5$ remains fully open even at isolated antimony vacancies.
A more disordered crystal shows a V-shaped spectrum, but this alone does not establish gap nodes.
A pair-density wave, a spatially modulated superconducting state, can induce bidirectional $4\times4$ charge order.
At both biases tested, we find no detectable signal at the corresponding wave vectors.
This constrains the STM contrast, not the underlying order.}}

\end{document}